\documentclass[sigconf,nonacm]{acmart}
\AtBeginDocument{%
  }

\usepackage{booktabs}
\renewcommand\footnotetextcopyrightpermission[1]{}
\setcopyright{none}
\acmConference[CSCW 2026 Workshop: Women’s Health as Cooperative Work: Participatory AI Across Care, Community, and Policy]{CSCW 2026 WHCW Workshop}{October 11, 2026}{Salt Lake City, UT, USA}
\acmYear{2026}
\begin{document}


\title{Designing MamaMoves: Self and Collaborative Supports for Lowering Sedentary Behaviors During Pregnancy}

\author{Fatemeh Nazaritiji}
\orcid{0009-0003-7105-2326}
\email{fatemeh-nazaritiji@uiowa.edu}
\affiliation{
  \institution{University of Iowa}
   \country{USA}
}

\author{Lucas M. Silva}
\orcid{0000-0001-9795-9071}
\email{lucas-silva@uiowa.edu}
\affiliation{
  \institution{University of Iowa}
   \country{USA}
}

\renewcommand{\shortauthors}{Nazaritiji \& Silva}


\begin{abstract}

Adverse pregnancy outcomes (APOs), including hypertensive disorders of pregnancy, preterm delivery, gestational diabetes, and small-for-gestational-age delivery, are pregnancy complications that can affect maternal and infant health. Sedentary behavior and physical activity are associated with differences in the risk of adverse pregnancy outcomes. We designed MamaMoves as a prototype to help pregnant people track sedentary periods, provide educational content, and mediate health coaching and social peer support. With MamaMoves, we plan to explore how trusted social support people (\textit{e.g.}, partners, friends, or family members) could better provide appropriate and collaborative care while still preserving the control of the pregnant person over their preferences for sharing information and receiving care and support. We identify three related design tensions: involving support people without reducing autonomy; sharing behavioral data while preserving privacy and control over information; and supporting empathetic accountability without creating unwanted pressure or surveillance. We bring these questions to the workshop to explore how feminist perspectives can inform the design of collaborative pregnancy care and to gather feedback that can guide the continued development of MamaMoves.
\end{abstract}



\maketitle
\pagestyle{plain}
\thispagestyle{plain}

\noindent\textbf{Workshop:}
CSCW 2026 -- Women's Health as Cooperative Work:
Participatory AI Across Care, Community, and Policy
(October 11, 2026).

\par\smallskip
\noindent\textbf{Proceedings index:}
\url{https://arxiv.org/abs/2611.03776}

\par\smallskip
\noindent\textbf{Assigned report number:}
\texttt{CSCW-WHCW-2026-08}

\par\medskip

\section{Introduction}

Adverse pregnancy outcomes (APOs) are pregnancy complications that can affect maternal and infant health \cite{parikh2021}. Higher sedentary behavior and lower light-intensity physical activity during pregnancy have been associated with greater risk of adverse pregnancy outcomes, including hypertensive disorders of pregnancy \cite{baronegibbs2026,whitaker2026}. Reducing sedentary behavior through movement and physical activity may therefore be relevant to reducing risk for adverse pregnancy outcomes. However, goals centered on structured exercise may be difficult to maintain during pregnancy as individual needs and circumstances change. Light physical activity, such as movement throughout the day, may provide a more achievable target for reducing sedentary time.

People may also differ in their motivation or ability to work toward lower-sedentary behavior goals during pregnancy. Prior pregnancy interventions have used health coaching to support physical activity and reduce sedentary behavior \cite{inspirespring,spring2024}. Social support may provide another way to support these goals, particularly when support can be adapted to individual preferences and circumstances.

Prior qualitative work on pregnancy counseling found that pregnant patients generally viewed provider advice positively, but counseling was often limited in detail. Providers also reported barriers to delivering effective counseling, including limited time, inadequate training, and concerns about the sensitivity of the topic \cite{whitaker2016}. These findings suggest that pregnancy-related guidance may benefit from being structured while remaining responsive to individual needs and circumstances. Related mHealth work in another caregiving context has used brief lessons, reflection prompts, and skill-building activities to provide caregivers with guidance for supporting behavioral change \cite{cibrian2025}. Therefore, we plan to explore self-tracking and social support for reducing sedentary behavior during pregnancy. 

We built MamaMoves as a research prototype that combines wearable and smartphone-based self-tracking, educational content, and integrates with peer support and an expert coach professional. We are interested in how trusted social support people, such as partners, friends, or family members, could provide appropriate and collaborative support while preserving the pregnant person's control over information sharing and care.

This work raises design questions around autonomy, data sharing and privacy, and empathetic accountability. We bring discussion points to the workshop to explore how feminist perspectives can inform the design of collaborative pregnancy care and to gather feedback that can guide the continued development of MamaMoves.


\section{MamaMoves and Collaborative Social Support Designs}

\subsection{MamaMoves for Self-Tracking and Learning}

MamaMoves is a prototype designed to help pregnant people reduce sedentary behavior and increase light physical activity (\textit{i.e.}, ``Move more, sit less''). We designed MamaMoves as apps for smartwatch and phone that integrate self-tracking visualizations, just-in-time prompts, and educational content. The system continuously tracks sedentary behavior via physical activity and uses these data to provide feedback and timely prompts throughout the day. The glanceable visualization uses a chrysalis metaphor to depict two-hour block sections of a day that are colored/filled when enough movement is detected (Figure 1). The smartphone app also provides educational content and self-reflection prompts (\textit{e.g.}, Figure 1).

\begin{figure*}[t]
    \centering
    \includegraphics[width=\linewidth]{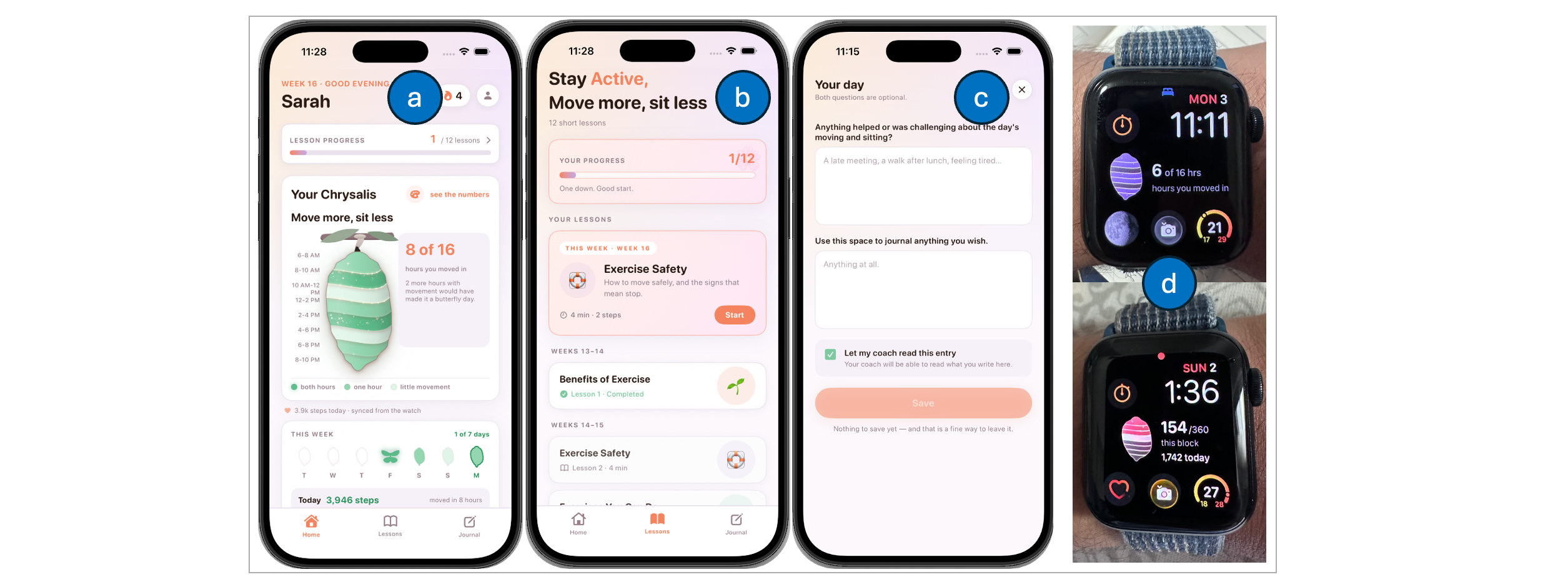}
    \caption{MamaMoves self-tracking interfaces shown on smartphone and wearable devices.}
    \Description{Screenshots of the MamaMoves smartphone application and wearable activity-monitor interfaces showing activity tracking and feedback.}
    \label{fig:self-tracking}
\end{figure*}

Because MamaMoves includes self-reflection as part of its tracking experience, prior work informs understanding how people may reflect on tracked data over time, from immediately after data collection to longer-term reflection on patterns \cite{louie2025}. Therefore, MamaMoves provides weekly and monthly views of sedentary behavior patterns.

\begin{figure}[t]
    \centering
    \includegraphics[width=\columnwidth]{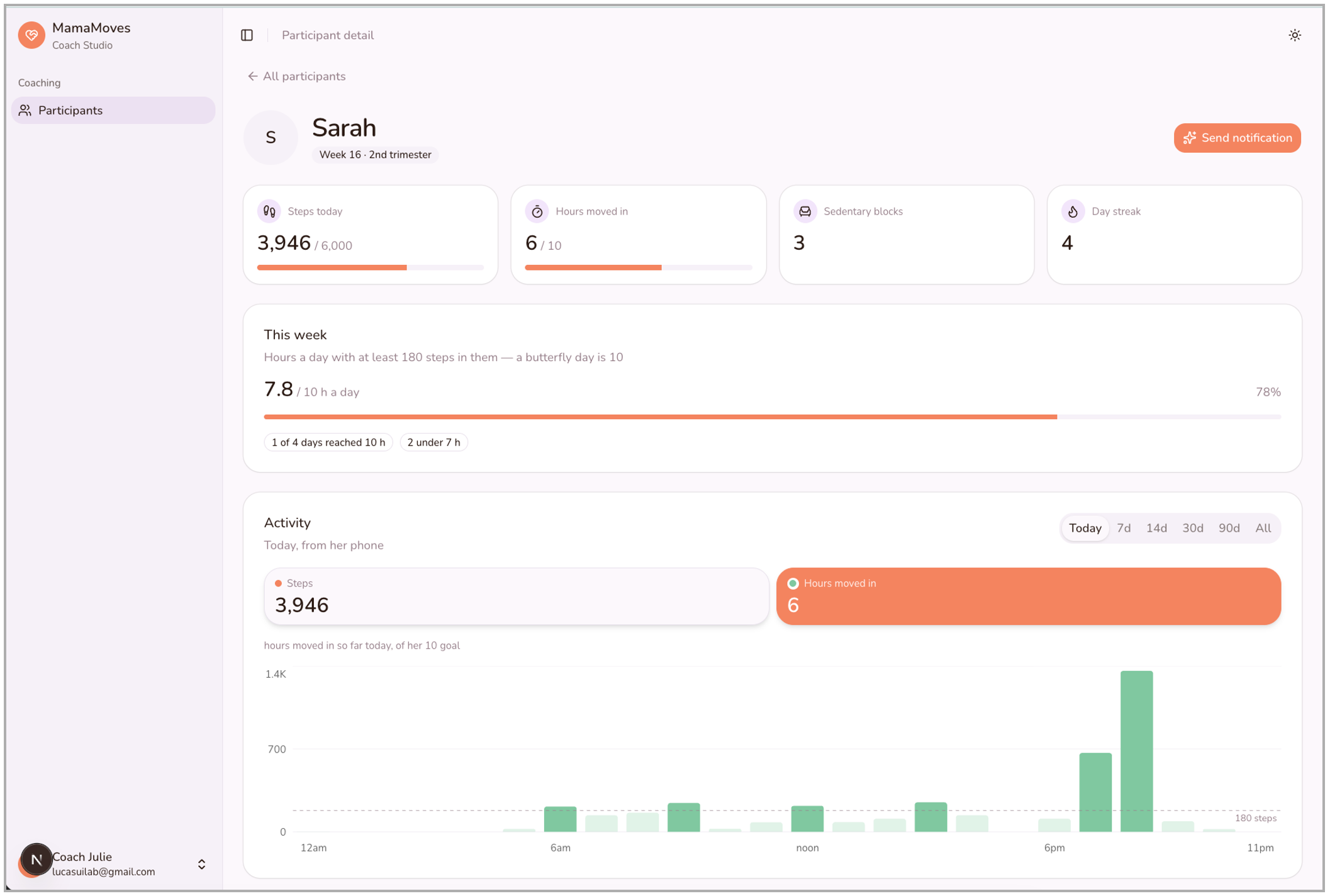}
    \caption{MamaMoves coach dashboard showing participant activity and progress information.}
    \Description{A coach-facing MamaMoves dashboard showing participant activity and progress, including steps, hours moved, sedentary blocks, day streak, and activity over time.}
    \label{fig:coach-dashboard}
\end{figure}

\subsection{MamaMoves for Expert and Social Support}

\begin{figure}[t]
    \centering
    \includegraphics[width=\columnwidth]{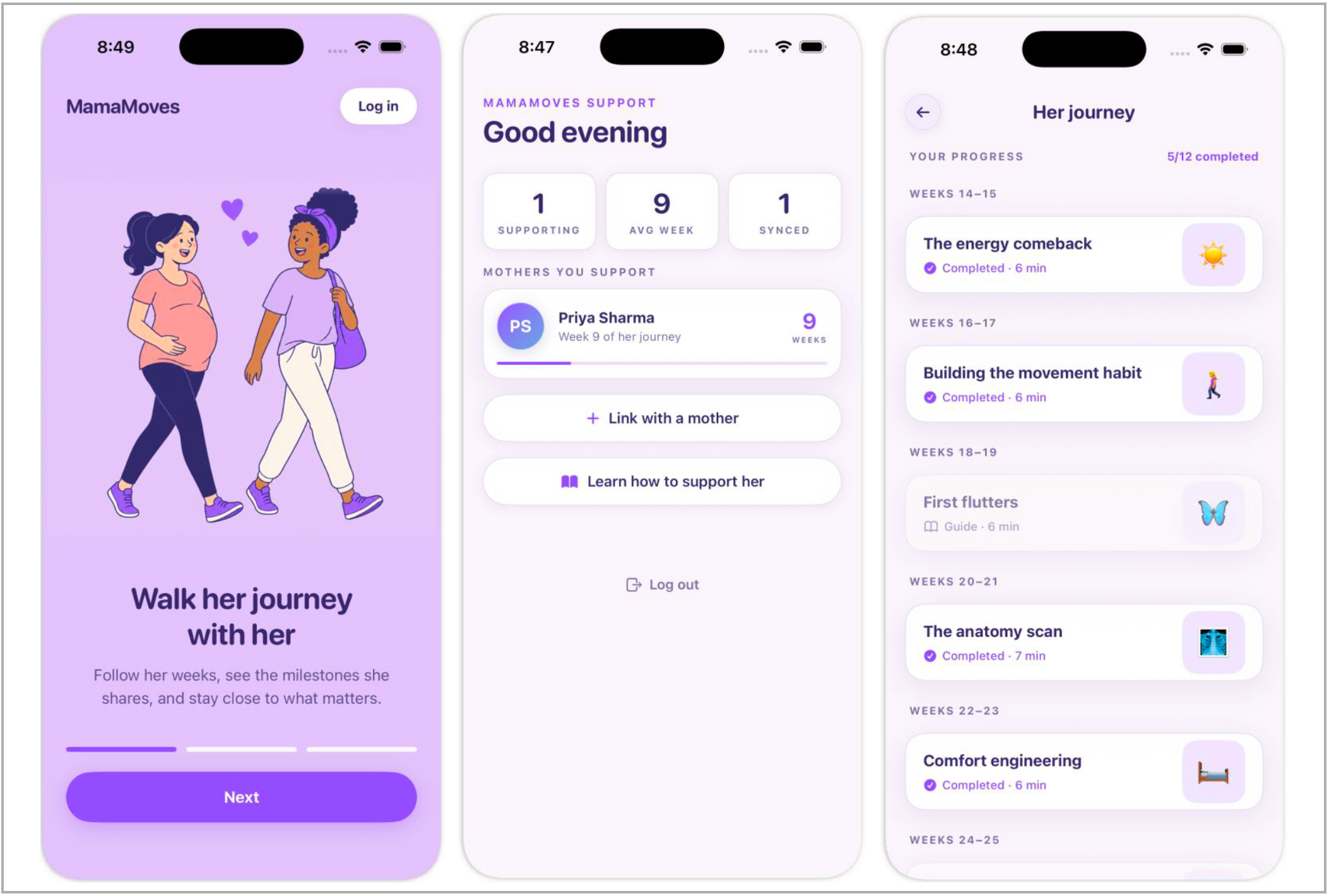}
    \caption{MamaMoves Support Person App showing opportunities to follow the pregnant person’s learning journey alongside them, weekly guidance, and support-person views.}
    \Description{Three screenshots from the MamaMoves Support Person App showing a list of supported participants, weekly guidance, and a support person's view of the pregnant person's journey.}
    \label{fig:support-person}
\end{figure}

Health coaches can support pregnant people by providing encouragement, feedback, accountability and more \cite{inspirespring,spring2024}. With MamaMoves, a coach-facing dashboard provides a view of participant activity and progress that can support routine, individualized coaching sessions (Figure~\ref{fig:coach-dashboard}). In addition,  MamaMoves includes a support app component that allows a pregnant person to select a support person and control what information is shared with them on a separate companion app (Figure~\ref{fig:support-person}).

Building on these design components, we propose involving one or more trusted social support people, such as partners, friends, or family members, as part of collaborative care \cite{lu2024collaborative,lu2024social,pina2017}. Prior work on family-centered health tracking similarly suggests that tracking and caregiving can be distributed across multiple people rather than treated as an individual activity \cite{pina2017,grimes2009family}.

Rather than simply giving support people access to behavioral data, MamaMoves provides them with structured instruction in evidence-based health coaching strategies and adaptive guidance on how to offer contextually appropriate support. 

This support could include timely encouragement and empathetic accountability in response to the pregnant person's behavioral data. At the same time, the pregnant person would retain control over what data are shared with each support person and the nature of the support they wish to receive.


\section{Design Tensions}

Our planned design and deployment of MamaMoves retains three related tensions that complicate what it means to keep the pregnant person in control: control over care, control over information, and control over support.

\subsection{Support and Autonomy}

Involving trusted social support people could extend MamaMoves from an individual behavior-change intervention to a more collaborative form of pregnancy care \cite{lu2024collaborative,lu2024social,pina2017}. However, involving another person in care also raises questions about autonomy and control \cite{lu2024collaborative}. A support person may provide encouragement and empathetic accountability, and their involvement might also influence how the pregnant person makes decisions about their own care. We therefore want the pregnant person to remain at the center of decisions about their care and determining the form of support they receive. This leads us to explore how MamaMoves can involve trusted support people while keeping the pregnant person in control of decisions about collaborative care.

\textbf{Design question:} How can support be designed without reducing the pregnant person's autonomy or control over their care?

\subsection{Data Sharing and Privacy}

Involving a support person raises questions about what behavioral data should be shared and who should control that sharing \cite{lu2024collaborative}. Prior work found that collaborative pregnancy tracking can involve either dividing different types of data among stakeholders or collectively monitoring the same information, suggesting that data-sharing boundaries may need to accommodate different forms of collaboration \cite{lu2024collaborative}. This raises a related design question for MamaMoves: what information should a support person be able to access, what should remain private, and how to define and control these boundary within systems? We therefore want to explore how MamaMoves could allow pregnant people to decide what and how information is shared with each support person.

\textbf{Design question:} What could be shared with a support person, and how should the pregnant person control that sharing?

\subsection{Empathetic Accountability and Pressure}

MamaMoves seeks to guide support people in providing timely, appropriate encouragement and empathetic accountability in response to the pregnant person's behavioral data. However, pregnant people may differ in how they want others to support their health goals. Reminders or accountability may feel supportive for some people but intrusive or pressuring for others, particularly when another person can see their behavioral data. Prior work on collaborative pregnancy tracking similarly found that stakeholders can have different levels of interest in tracking and different roles in pregnancy-related data practices \cite{lu2024collaborative,lu2024social}. We therefore want to explore how MamaMoves can support empathetic accountability while allowing pregnant people to shape the type, timing, and extent of support they receive.

\textbf{Design question:} How can MamaMoves support empathetic accountability without creating unwanted pressure or surveillance?


\section{Workshop Participation}

During the workshop, we hope to have discussions on how technology can support collaborative pregnancy care while preserving the pregnant person's control over information sharing and collaborative support. In particular, we seek to discuss three design tensions: how trusted support people can be involved without reducing autonomy, how behavioral data can be shared while preserving privacy and control, and how support can provide empathetic accountability without becoming unwanted pressure or surveillance. We are also interested in how feminist perspectives can inform these discussions, particularly around autonomy, privacy, data sharing, and power in pregnancy self-tracking. Finally, we hope to learn from workshop participants about related approaches to socially supported health technologies and use their feedback to inform the continued development of MamaMoves.


\bibliographystyle{ACM-Reference-Format}
\bibliography{references}

\end{document}